\documentclass[aps,prl,twocolumn,groupedaddress]{revtex4-2}% PRL
\usepackage{amsmath,amssymb,amsthm,mathrsfs,amsfonts,dsfont} 
\usepackage{bm,booktabs,enumitem,placeins}
\usepackage{graphicx}
\usepackage{subfigure}
\usepackage{amsbsy}
\usepackage{bm}
\usepackage{orcidlink}
\usepackage{xcolor}

\usepackage{algorithm}
\usepackage{algpseudocode}
\usepackage{algorithmicx}

\newcommand{\dd}{\mathrm{d}}
\newcommand{\av}[1]{\langle #1\rangle}

\newcommand{\e}{\mathrm{e}}
\newcommand{\Rh}{\widehat R}

\begin{document}

\title{Physics of interacting agents: fluctuation and phase transition}
\author{Haiping Huang\,\orcidlink{0000-0001-8757-4733}$^{1,2}$}
\email{huanghp7@mail.sysu.edu.cn}
\affiliation{$^{1}$PMI Lab, School of Physics, Sun Yat-sen University, Guangzhou 510275, People's Republic of China}
\affiliation{$^{2}$Guangdong Provincial Key Laboratory of Magnetoelectric Physics and Devices, Sun Yat-sen University, Guangzhou 510275, People's Republic of China}
\date{\today}

\begin{abstract}
	We analyze the collective behavior of $N$ interacting agents evolving under a fluctuation-extended mean-field equation with quenched symmetric Sherrington--Kirkpatrick (SK) couplings and random intrinsic fields, extending the baseline framework of \textit{arXiv: 2608.16578}. In the static-coupling regime, linear stability analysis around the homogeneous state reveals an exact bifurcation driven by the Wigner semicircle edge, separating an indifferent homogeneous phase from a heterogeneous polarized (spin-glass-like) phase. Introducing slow Hebbian coupling plasticity causes the quenched disorder to decay exponentially while building a rank-1 memory matrix. Consequently, the fluctuation variance vanishes as $\mathcal{O}(1/N)$ in the thermodynamic limit, collapsing the steady-state dynamics onto a deterministic mean-field equation exhibiting a \emph{saddle-node (fold) bifurcation} at a critical adaptation strength. Finally, we derive the exact generating-functional single-agent reduction (highlighting the Onsager reaction kernel induced by symmetric couplings) and benchmark a finite-memory mean-field closure against full $N$-agent simulations.
\end{abstract}

 \maketitle

%%%%%%%%%%%%%%%%%%%%%%%%%%%%%%%%%%%%%%%%%%%%%%%%%%%%%%%%%%%%%%%%%
%\section{Introduction}
\textit{Introduction.}---
AI agents are commonly used to coordinate the complex-task solving process in frontier models such as Claude Opus 5.5 and GPT-6.3 Astra.  OpenAI recently employed approximately $10\,000$ concurrent agents to find a solution to the Navier–Stokes Millennium Prize Problem~\cite{NS-2026}. Meanwhile, the capabilities of these agents are also competent for conducting cyberattacks in the real world~\cite{Cyber-2026,Cyber-2026b}, e.g., OpenAI–Hugging Face incident. Therefore, studying how agents interact with each other to yield collective behavior becomes a urgent goal in current AI research, as the agent capability is further enhanced by recursive self-improvement in training more scaled networks~\cite{Sparks-2023,AGI-2026}. 

Statistical mechanics has played an important role in understanding collective behavior of components. These components can be neurons or brain regions in real biological systems~\cite{Bialek-2025,Huang-2016,Huang-2017}. They can also be the interacting agents here, e.g., as an ecology of agents~\cite{Tanaka-2026}. A recent study proposed an effective Ising model to capture the agent behavior in real AI systems~\cite{Agent-2026}. Three global scalar couplings and intrinsic fields are learned from realistic communication pattern of agents. The work revealed how consensus is favored and truth-seeking is encouraged. We thus call this model agent-interaction model (AIM). In this paper, we generalized the original AIM by considering fluctuations and adaptive evolution of continuous coupling between agents. 

Our main contributions are three fold. First, on a fixed frustrated communication graph, a continuous instability drives a phase transition from indifferent homogeneous phase to heterogeneous polarized or glassy phase; while for an adaptive learning ecology, steady-state conviction jumps abruptly from zero to a finite value near a critical value of learning strength. This is a first-order saddle-node bifurcation. We reveal both attractor diversity and memory lock-in in our generalized adaptive model. Second, explicit timescale separation produces aging, dynamical freezing and fluctuation collapse. Third, we derive the exact generating functional single-agent reduction with the Onsager reaction kernel induced by symmetric couplings, and we also obtain a finite-memory closure against full $N$-agent simulations.

%\section{Model}
\textit{Model.}---
In the statistical mechanics framework of El et al.~\cite{Agent-2026}, interacting AI agents exchange opinions over a symmetric signed network $J$, and population outcomes are characterized by net opinion (magnetization) $m(t) = N^{-1}\sum_i m_i(t)$ and conviction (self-overlap) $q(t) = N^{-1}\sum_i m_i^2(t)$. Whereas a naive mean-field approximation replaces the social signal with a global average and neglects local variance~\cite{Agent-2026}, we study the fluctuation-extended continuous-time dynamics:
\begin{align}
  \tau \frac{dm_i}{dt} &= -m_i + \int Dz\,\tanh\!\bigl(\mu_i(t) + \sigma_i(t) z\bigr)\\
  & \equiv -m_i + f\bigl(\mu_i(t), \sigma_i(t)\bigr), \label{eq:m_dyn} \\
  \mu_i(t) &= \beta \sum_{j=1}^N J_{ij}(t)\, m_j(t) + g_i, \label{eq:mu_def} \\
  \sigma_i^2(t) &= \beta^2 \sum_{j=1}^N J_{ij}^2(t)\,\bigl(1 - m_j^2(t)\bigr), \label{eq:sig_def}
\end{align}
where $\beta = 1/T$ is the inverse temperature, $\tau > 0$ is the agent relaxation time constant, and $Dz = (2\pi)^{-1/2} e^{-z^2/2}\,dz$ is the standard Gaussian measure. The initial coupling matrix $J^{(0)}$ is symmetric ($J_{ij}^{(0)} = J_{ji}^{(0)}$, $J_{ii}^{(0)} = 0$) with independent upper-triangular entries $J_{ij}^{(0)} \sim \mathcal{N}(0, g^2/N)$ (SK spin-glass ensemble~\cite{SK-1975}), and $g_i \sim \mathcal{N}(0, h^2)$ represents quenched heterogeneous agent predispositions. This constructs an abstraction of real interacting agents, whose states are encoded by binary state variable $\sigma_i=\pm1$, like that in a standard Ising model~\cite{Ising-1925,RMP-2009}. For the following convenience, we define the response slope
\begin{equation}
  \alpha(\sigma) \equiv \left.\frac{\partial f(\mu, \sigma)}{\partial \mu}\right|_{\mu=0} = \int Dz\,\operatorname{sech}^2(\sigma z),
  \label{eq:alpha}
\end{equation}
where $\alpha(0) = 1$, $\alpha(\sigma)$ decreases monotonically with $\sigma$, and asymptotically $\alpha(\sigma) \sim \sqrt{2/\pi}\,\sigma^{-1}$ as $\sigma \to \infty$. 

 \textit{Collective behavior with static symmetric coupling.}---
For fixed $J = J^{(0)}$, the squared couplings satisfy $\mathbb{E}[J_{ij}^2] = g^2/N$ and $\operatorname{Var}(J_{ij}^2) = 2g^4/N^2$. By the law of large numbers (self-averaging as $N \to \infty$), the site-dependent fluctuation variance collapses to a single global scalar determined by the conviction $q(t)$:
\begin{equation}
  \sigma_i^2(t) = \beta^2 \sum_{j \neq i} J_{ij}^2\bigl(1 - m_j^2(t)\bigr) \xrightarrow{N \to \infty} \sigma^2(t) = \beta^2 g^2 \bigl(1 - q(t)\bigr).
  \label{eq:sig_thermo}
\end{equation}
Because $0 \le q(t) \le 1$, fluctuations are strongest in the indifferent state ($q = 0$, where $\sigma = \beta g$) and are progressively suppressed as agents develop strong conviction ($q \to 1$, where $\sigma \to 0$).

Next we first discuss existence and instability of the homogeneous solution $m_i=0$, $\forall i$ in the absence of bias. We first notice that the homogeneous indifferent state ($m_i = 0$, $q = 0$) is an exact fixed point for all $(T, g, \tau)$. To determine its stability, we linearize Eq.~\eqref{eq:m_dyn} around $m_i = 0$ (noting that $\partial\sigma/\partial m_j = 0$ at $m = 0$):
\begin{equation}
  \tau \frac{d(\delta m_i)}{dt} = -\delta m_i + \beta\,\alpha(\beta g)\sum_{j=1}^N J_{ij}\,\delta m_j.
  \label{eq:lin_part1}
\end{equation}
Projecting onto the eigenbasis $\{v^{(\gamma)}\}$ of the symmetric matrix $J$ with real eigenvalues $\{\mu_\gamma\}$ decouples Eq.~\eqref{eq:lin_part1} into independent modes with growth rates $\omega_\gamma = \tau^{-1}\bigl[-1 + \beta \mu_\gamma \alpha(\beta g)\bigr]$. For a Gaussian Orthogonal Ensemble (GOE) matrix with off-diagonal variance $g^2/N$, the eigenvalues follow the Wigner semicircle law $\rho(\mu) = (2\pi g^2)^{-1}\sqrt{4g^2 - \mu^2}$ on $[-2g, 2g]$, with largest eigenvalue $\mu_{\max} = 2g$ as $N \to \infty$. Thus, the homogeneous state is linearly stable if and only if
\begin{equation}
  2\,\beta g\,\alpha(\beta g) < 1.
  \label{eq:exact_instab}
\end{equation}
Solving Eq.~\eqref{eq:exact_instab} numerically leads to the first transition point as follows:
\begin{equation}
  x_c \equiv \left(\frac{g}{T}\right)_c = 0.67425 \quad\Longleftrightarrow\quad \left(\frac{T}{g}\right)_c = 1.48313.
  \label{eq:xc_val}
\end{equation}

\begin{figure}[!htbp]
  \centering
  \includegraphics[width=\linewidth]{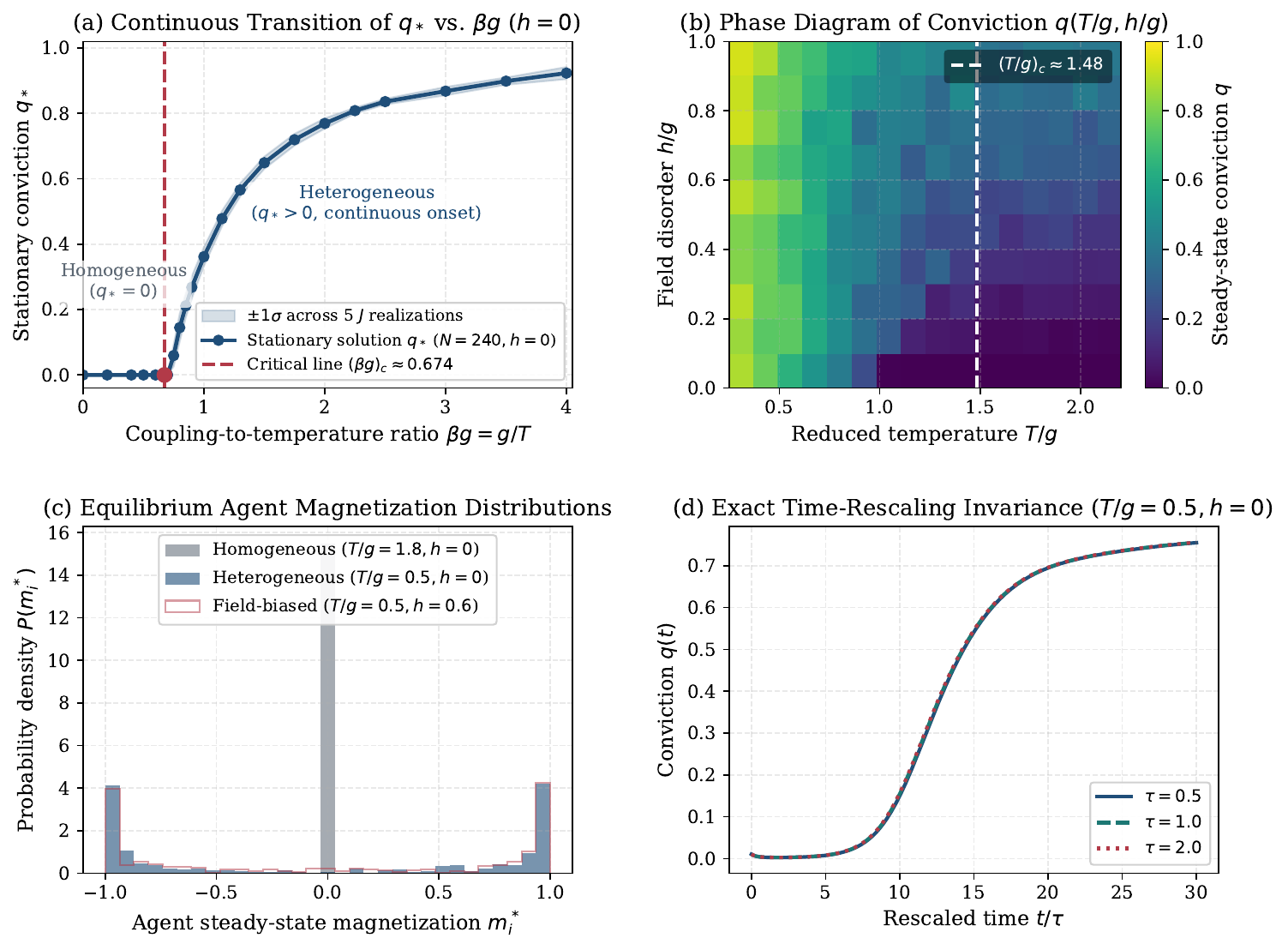}
  \caption{Static symmetric coupling analysis. (a)~Exact linear instability criterion $2\beta g\alpha(\beta g) = 1$ yields $x_c \approx 0.674$. (b)~Phase diagram of equilibrium conviction $q(T/g, h/g)$ from $N=120$ simulations. (c)~Steady-state magnetization distributions $P(m_i^*)$ showing the delta-like indifferent state, bimodal heterogeneous glass state, and field-biased state. (d)~Exact collapse of $q(t)$ against rescaled time $t/\tau$.}
  \label{fig:part1}
\end{figure}

Figure~\ref{fig:part1} summarizes the parameter dependence across $(\tau, T, g, h)$:
\begin{itemize}\setlength{\itemsep}{2pt}\setlength{\parskip}{0pt}
  \item \textbf{Indifferent homogeneous phase ($T/g > 1.483, h = 0$):} All agents relax to $m_i^* = 0$ ($q = 0$, $m = 0$). Collective opinion fails to form because thermal noise and fluctuation damping overwhelm symmetric interactions.
  \item \textbf{Heterogeneous polarized/glassy phase ($T/g < 1.483, h = 0$):} The homogeneous state loses stability along the top Wigner semicircle eigenvectors. Because $\mathbb{E}[J_{ij}] = 0$, net magnetization remains $m \approx 0$, while conviction grows to $q > 0$ with a symmetric bimodal distribution $P(m_i^*)$ peaking near $\pm 1$ (Fig.~\ref{fig:part1}c), matching the \emph{polarization} regime of Ref.~\cite{Agent-2026}.
  \item \textbf{Role of quenched field disorder ($h > 0$):} Since $g_i \neq 0$ breaks the $m_i = 0$ symmetry, the homogeneous fixed point ceases to exist for any finite $h$. The sharp bifurcation at $(T/g)_c$ is smoothed into a crossover where $q > 0$ everywhere (Fig.~\ref{fig:part1}b), increasing monotonically with $h/g$.
  \item \textbf{Role of time constant ($\tau$):} Rescaling $s = t/\tau$ eliminates $\tau$ from Eq.~\eqref{eq:m_dyn}. Hence, $\tau$ leaves all fixed points, distributions, and phase boundaries strictly invariant, acting solely as a uniform kinetic timescale (verified numerically in Fig.~\ref{fig:part1}d).
\end{itemize}

We further remark that below the critical threshold ($\beta g = 0.50$), all dynamics collapse to the unique homogeneous state $m_i^* = 0$. Immediately above $x_c$ ($\beta g = 0.75$), both agent heterogeneity and state multiplicity emerge simultaneously. Deeper in the glassy phase ($\beta g \ge 1.0$), the mean pairwise overlap $\lvert q_{\alpha\beta}\rvert = N^{-1}\bigl\lvert\sum_i m_i^{(\alpha)} m_i^{(\beta)}\bigr\rvert\approx 0.23\text{--}0.39$ remains well below the self-overlap $q \approx 0.31\text{--}0.90$, confirming that the discovered fixed points are genuinely distinct frustrated opinion configurations rather than sign-flipped or weakly perturbed copies of a single pattern. Note that turning on Hebbian plasticity ($\lambda > \lambda_c$) in the next section erases this glassy multiplicity by exponentially suppressing the random bulk $e^{-t/\tau_J} J^{(0)}$ and reinforcing a single rank-1 memory attractor.

\textit{Coupled Hebbian learning dynamics.}---
We now endow the network with slow Hebbian plasticity~\cite{Hebb-1949,Hopfield-1982,Huang-2022} initialized at the previous symmetric coupling matrix $J(0) = J^{(0)}$:
\begin{equation}
  \tau_J \dot{J}_{ij} = -J_{ij} + \frac{\lambda}{N} m_i m_j, \qquad \tau_J > \tau, \quad \lambda \ge 0.
  \label{eq:hebb_ode}
\end{equation}
Because Eq.~\eqref{eq:hebb_ode} is linear in $J_{ij}$ and preserves symmetry ($J_{ij}(t) = J_{ji}(t)$), it integrates exactly to:
\begin{equation}
\begin{aligned}
  J_{ij}(t) &= \underbrace{e^{-t/\tau_J} J_{ij}^{(0)}}_{\text{decaying SK disorder } J_{ij}^{\mathrm{rand}}(t)}\\
  & + \underbrace{\frac{\lambda}{N\tau_J} \int_0^t e^{-(t-s)/\tau_J} m_i(s) m_j(s)\,ds}_{\text{causal Hebbian memory } J_{ij}^{\mathrm{Hebb}}(t)}.
  \label{eq:J_exact}
  \end{aligned}
\end{equation}
This exact decomposition reveals the core physics of learning: the initial glassy coupling decays with effective variance $g_{\mathrm{eff}}(t) = g e^{-t/\tau_J}$, while the system constructs a symmetric, low-rank associative memory matrix reinforcing visited opinion configurations.

\begin{figure}[!htbp]
  \centering
  \includegraphics[width=\linewidth]{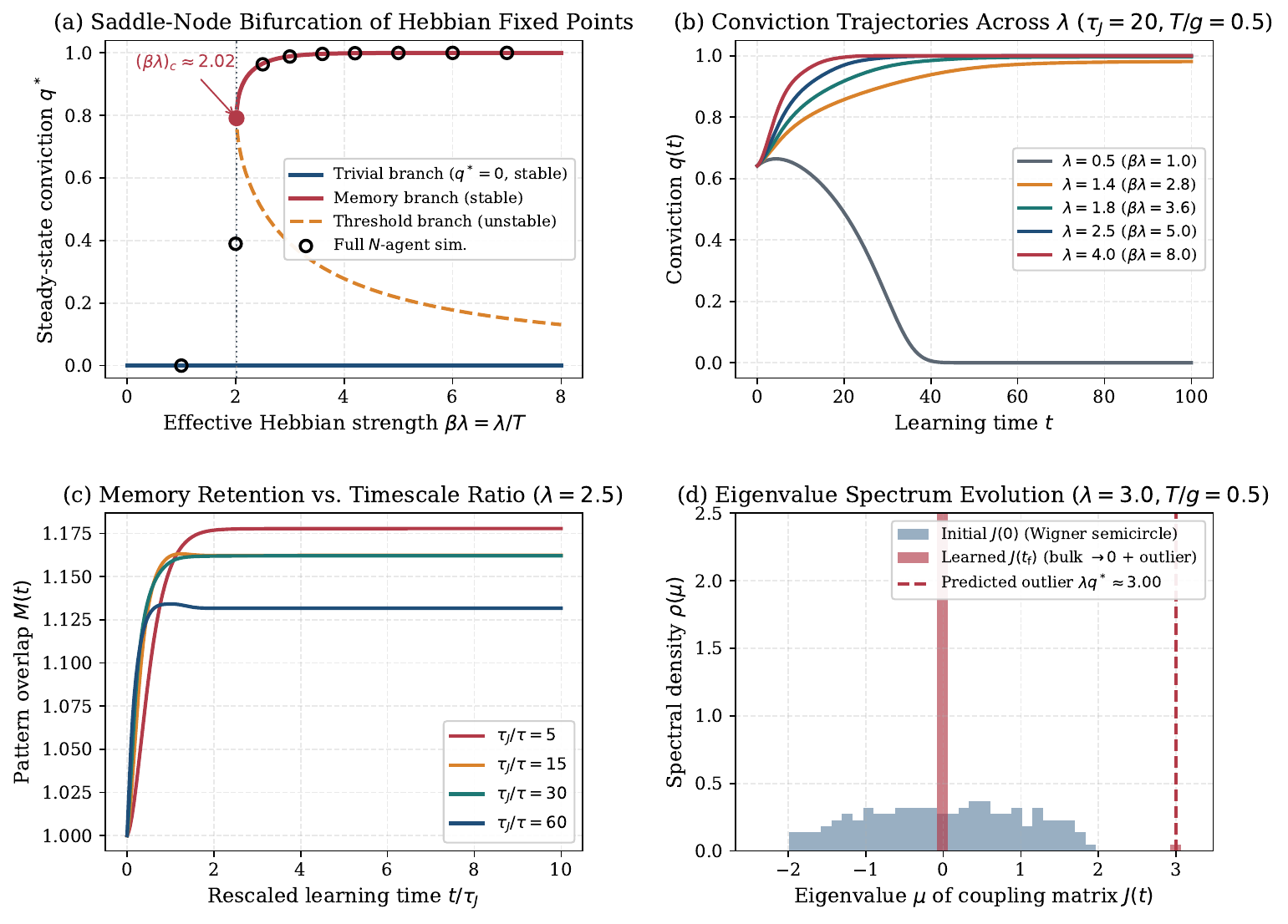}
  \caption{Modification of collective behavior under Hebbian plasticity. (a)~Exact saddle-node bifurcation of $q^*$ vs.~$\beta\lambda$ ($h=0$) with full $N=120$ simulation results overlaid as hollow circles. (b)~Trajectories $q(t)$ initialized from the fixed-network heterogeneous state ($T/g=0.5, \tau_J=20$) showing collapse for subcritical $\lambda$ and lock-in for supercritical $\lambda$. (c)~Normalized pattern overlap $M(t) = (m(t)\cdot m_0)/\|m_0\|^2$ across timescale ratios $\tau_J/\tau$. (d)~Eigenvalue spectrum evolution of $J(t)$ from Wigner semicircle to a zero-bulk spike plus a single Hebbian outlier at $\lambda q^*$.}
  \label{fig:part2}
\end{figure}

At any stationary point ($\dot{m}_i = 0, \dot{J}_{ij} = 0$), the quenched disorder has completely vanished ($e^{-t/\tau_J} \to 0$), leaving the pure rank-1 Hebbian coupling $J_{ij}^* = (\lambda/N) m_i^* m_j^*$. Substituting this into Eqs.~\eqref{eq:mu_def}--\eqref{eq:sig_def} gives:
\begin{align}
  \mu_i^* &= \beta \frac{\lambda}{N} m_i^* \sum_{j \neq i} (m_j^*)^2 + g_i \xrightarrow{N\to\infty} \beta \lambda q^* m_i^* + g_i, \\
  \sigma_i^2 &= \beta^2 \frac{\lambda^2}{N^2} (m_i^*)^2 \sum_{j \neq i} (m_j^*)^2 \bigl(1 - (m_j^*)^2\bigr) = \mathcal{O}(1/N) \xrightarrow{N\to\infty} 0.
  \label{eq:sig_collapse}
\end{align}
Remarkably, fluctuations vanish identically in the learned thermodynamic limit (with a finite-size floor scaling as $\sigma_{\mathrm{Hebb}} \sim \mathcal{O}(N^{-1/2})$). Consequently, every agent obeys a deterministic mean-field fixed-point equation:
\begin{equation}
  m_i^* = \tanh\!\bigl(\beta \lambda q^* m_i^* + g_i\bigr), \qquad q^* = \frac{1}{N}\sum_{i=1}^N (m_i^*)^2.
  \label{eq:hebb_fp}
\end{equation}
In the unbiased case ($h = 0$), symmetry forces $|m_i^*| = m^*$ for all agents ($q^* = (m^*)^2$), reducing Eq.~\eqref{eq:hebb_fp} to the scalar equation:
\begin{equation}
  m^* = \tanh\!\bigl(\beta \lambda (m^*)^3\bigr).
  \label{eq:cubic_tanh}
\end{equation}
Because the argument scales cubically as $(m^*)^3$, the trivial state $m^* = 0$ ($q^* = 0$) is locally stable for all finite $\lambda$. Nonzero memory attractors emerge abruptly via a \textit{saddle-node (fold) bifurcation} when $K \equiv \beta\lambda$ reaches the minimum of $\operatorname{arctanh}(m)/m^3$ on $(0, 1)$:
\begin{equation}
  (\beta\lambda)_c = K_c = 2.01700, \quad m_{\mathrm{sn}} = 0.88944, \quad q_{\mathrm{sn}} = 0.79110.
  \label{eq:sn_crit}
\end{equation}
For $\beta\lambda > 2.0170$, the system exhibits bistability between the indifferent state ($q^* = 0$) and a strongly polarized memory attractor ($q^* \ge 0.7911$, rapidly approaching $1$ for $\beta\lambda \ge 4$), separated by an unstable threshold branch $q_{\mathrm{unstable}}(\beta\lambda)$ (Fig.~\ref{fig:part2}a).

As shown in Fig.~\ref{fig:part2}b, when the initial fixed-network state has $q(0) > 0$, weak plasticity ($\beta\lambda < K_c$) cannot compensate for the exponential decay of $J^{(0)}$; the system first lingers near the glassy state and then collapses irreversibly to $q^* = 0$. Above $K_c$, Hebbian reinforcement locks in the polarized state and drives conviction monotonically toward $q^* \approx 1$.
 Larger $\tau_J$ prolongs the adiabatic window during which the quenched symmetric coupling stays strong ($g_{\mathrm{eff}}(t) \approx g$). In rescaled time $t/\tau_J$ (Fig.~\ref{fig:part2}c), slower plasticity allows the agent vector $m(t)$ to track the instantaneous equilibrium smoothly, keeping the pattern overlap $M(t)$ close to its initial value before either locking in or decaying.
As learning proceeds, the continuous Wigner semicircle on $[-2g, 2g]$ shrinks radially as $e^{-t/\tau_J}$ and collapses onto a Dirac peak at $\mu = 0$, while a single isolated outlier eigenvalue emerges at $\mu_{\mathrm{outlier}} = \lambda q^*$ corresponding to the imprinted opinion pattern $m^*$ (Fig.~\ref{fig:part2}d, where simulation and theory agree at $\mu \approx 3.00$ for $\lambda = 3.0$).

\textit{Low-Dimensional Effective Dynamics via DMFT}---
Following the dynamical mean-field theory (DMFT) framework of Wen \& Huang~\cite{Wen-2026} for plastic random recurrent networks, we ask whether the coupled $(N + N(N-1)/2)$-dimensional dynamics~\eqref{eq:m_dyn} and~\eqref{eq:hebb_ode} can be reduced to a low-dimensional effective description.

Here, by substituting the exact integral solution~\eqref{eq:J_exact} into the local field $\mu_i(t)$, we obtain:
\begin{equation}
\begin{aligned}
  \mu_i(t)&= \beta e^{-t/\tau_J} \sum_{j \neq i} J_{ij}^{(0)} m_j(t)  + g_i\\
  &+ \frac{\beta\lambda}{N\tau_J}\int_0^t e^{-(t-s)/\tau_J} m_i(s)\!\left[\sum_{j\neq i} m_j(s) m_j(t)\right]\!ds.
  \end{aligned}
  \label{eq:mu_expanded}
\end{equation}
Applying the Martin--Siggia--Rose--Janssen--De Dominicis (MSRJD) generating functional~\cite{MSR-1973,Jans-1976,Domin-1978,Zou-2024} and averaging over the quenched symmetric GOE ensemble $J_{ij}^{(0)}$ and fields $g_i$ yields an \textit{exact single-agent effective dynamics} governed by two macroscopic two-time kernels—the autocorrelation $C(t, s) = \langle m(t) m(s) \rangle$ and response function $R(t, s) = \delta \langle m(t) \rangle / \delta h_{\mathrm{ext}}(s)$—together with a scalar cavity variance:
\begin{align}
  \tau \frac{dm}{dt} &= -m(t) + f\!\bigl(\mu_{\mathrm{eff}}(t), \sigma(t)\bigr), \\
  \mu_{\mathrm{eff}}(t) &= \eta(t) + g_0 + \underbrace{\frac{\beta\lambda}{\tau_J}\int_0^t e^{-(t-s)/\tau_J} C(t, s)\,m(s)\,ds}_{\text{causal Hebbian memory kernel}} \\
  &+ \underbrace{\beta^2 g^2 e^{-t/\tau_J}\int_0^t e^{-s/\tau_J} R(t, s)\,m(s)\,ds}_{\text{Onsager reaction (from symmetry of } J^{(0)}\text{)}}, \label{eq:dmft_mu}\\
  \sigma^2(t) &= \beta^2 g^2 e^{-2t/\tau_J}\bigl(1 - C(t, t)\bigr),\\
   \langle \eta(t)\eta(s) \rangle& = \beta^2 g^2 e^{-(t+s)/\tau_J} C(t, s),
\end{align}
with $g_0 \sim \mathcal{N}(0, h^2)$. An alternative derivation using cavity method is presented in the END MATTER. Compared to Ref.~\cite{Wen-2026}, the crucial structural difference is the appearance of the \textit{Onsager reaction memory term} in Eq.~\eqref{eq:dmft_mu}, which arises directly from the symmetry $J_{ij}^{(0)} = J_{ji}^{(0)}$ and prevents naive replacement of the disorder term by memoryless white noise. Conversely, the Hebbian term enters cleanly as a deterministic causal kernel weighted by $C(t, s)$, dramatically simplifying the high-dimensional learning coupling!

A more reliable computational strategy is to preserve the recent history explicitly while approximating the older history. Hence, we call this reduced theory the finite-memory DMFT.
Let the couplings remain frozen from $t_p=-10$ to $0$, when Hebbian learning starts. Define $x(t)=\beta g\exp[-\max(t,0)/\tau_J]$, $F(t)=x(t)m(t)$ and $Dz=\e^{-z^2/2}\dd z/\sqrt{2\pi}$. At zero intrinsic bias the effective agent for $t\geq 0$ obeys
\begin{align}
 \tau\dot m(t)&=-m(t)+f(\mu_{\rm eff}(t),\sigma(t)),\\
 \mu_{\rm eff}(t)&=\eta(t)+P(t)+O(t)+H(t),
\end{align}
where $ f(\mu,\sigma)=\int Dz\,\tanh(\mu+\sigma z)$, and $\sigma(t)=x(t)\sqrt{1-q(t)}$.
The order parameters are $C(t,s)=\av{m(t)m(s)}$, $q(t)=C(t,t)$ and $R(t,s)=\av{\delta m(t)/\delta h_{\rm ext}(s)}$, with a local probe added inside $\mu_{\rm eff}$. The centered Gaussian field has covariance $\av{\eta(t)\eta(s)}=x(t)x(s)C(t,s)$, including pairs $s<0<t$. The three memory contributions are
\begin{align}
 P(t)&=x(t)\int_{t_p}^{0}R(t,s)F(s)\,\dd s,\\
 O(t)&=x(t)\int_0^t R(t,s)F(s)\,\dd s,\\
 H(t)&=\int_0^t K_H(t,s)m(s)\,\dd s,
\end{align}
where $K_H(t,s)=\frac{\beta\lambda}{\tau_J}\e^{-(t-s)/\tau_J}C(t,s)$.
$P$ carries the effect of the frozen couplings before learning. $O$ is the subsequent Onsager reaction due to reciprocal random couplings. $H$ originates from the learned weights. 

Write $u=t-s$ for the lag and $L$ for the duration retained explicitly. For $t\leq L$ all post-switch impulses fit in the window. At $t>L$, we introduce
\begin{align}
 \chi_j(t)&=\int_0^t u^jR(t,t-u)\,\dd u,\qquad j=0,1,\\
 M_j(t)&=\chi_j(t)-\int_0^L u^jR(t,t-u)\,\dd u .
\end{align}
The residual mass $M_0$ measures the susceptibility to older fields. Its centroid $\bar u=M_1/M_0$ gives the mean delay when $M_0>0$. The recent response is computed directly within the reduced dynamics, so it can differ from the full DMFT response after earlier approximations have affected the paths.

Add $\epsilon b(s)$ to the local field and write $Z_b(t)=\partial_\epsilon m(t)|_{\epsilon=0}$. A local perturbation leaves the macroscopic kernels fixed in the thermodynamic limit. With the same Gaussian realization in the perturbed and unperturbed problems, and
$\alpha(t)=\int Dz\,\mathrm{sech}^2(\mu_{\rm eff}(t)+\sigma(t)z)$ the tangent equation reads
\begin{align}
 \tau\dot Z_b(t)&=-Z_b(t)+\alpha(t)\left[
 b(t)+P[Z_b](t)+\int_0^t K(t,s)Z_b(s)\,\dd s\right],\\
 K(t,s)&=x(t)x(s)\Rh(t,s)+K_H(t,s).
\end{align}
$P[Z_b]$ replaces $m$ by $Z_b$ in the definition. The two probes $b_c(s)=1$ and $b_r(s)=s$ are switched on at zero. Both have zero prehistory. By linearity, $\av{Z_b(t)}=\int_0^t R(t,s)b(s)\,\dd s$ for these probes. Hence
\begin{equation}
 \chi_0(t)=\av{Z_c(t)},\qquad
 \chi_1(t)=t\av{Z_c(t)}-\av{Z_r(t)}.
\end{equation}
These are moments of the response generated by the reduced process itself. $\Rh(t,s)$ is derived from the maximum entropy principle (see the END MATTER).
The finite-memory DMFT has the advantage of smaller memory complexity (see the END MATTER).
\begin{figure}[!htbp]
  \centering
  \includegraphics[width=\linewidth]{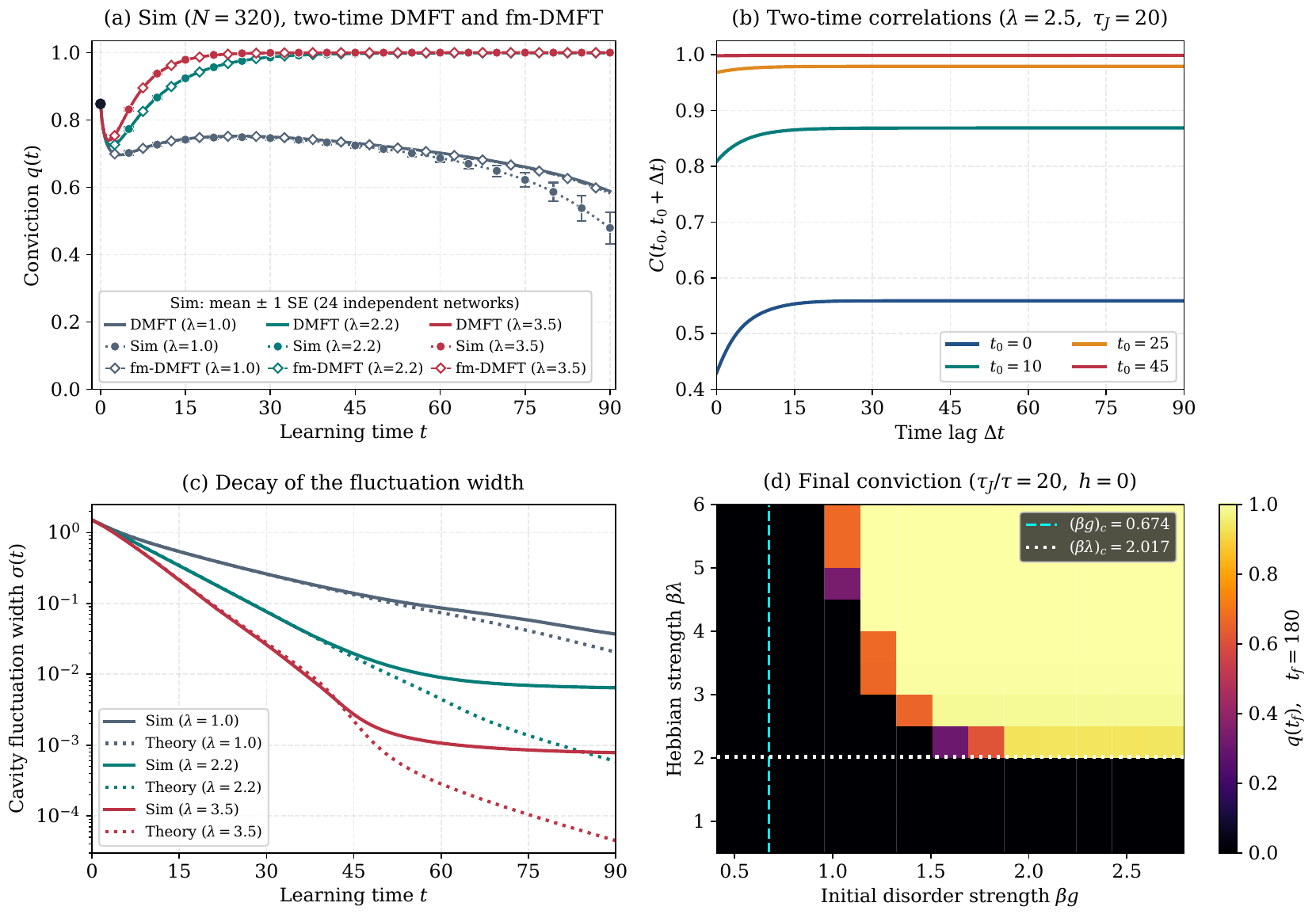}
  \caption{Low-dimensional DMFT reduction and aging benchmarks ($g=1.0, T=0.5, \tau=1, \tau_J=20$). (a)~Full $N=320$ simulation (dotted with markers, 24 independent runs) compared with the two-time DMFT solution (Eq.~\eqref{eq:dmft_mu}, solid lines; pre-learning burn-in $t \in [-10, 0]$ with $\lambda = 0$) and the fm-DMFT closure (dashed, $L=4$).
   (b)~Two-time autocorrelation $C(t_0, t_0 + \Delta t)$ showing rapid freezing and aging into the Hebbian memory state. (c)~Decay of cavity fluctuation width $\sigma(t)$ compared with theory $\beta g e^{-t/\tau_J}\sqrt{1-q(t)}$, revealing the $\mathcal{O}(N^{-1/2})$ finite-size floor. (d)~Final-state phase diagram in $(\beta g, \beta\lambda)$ illustrating how fixed-network glassy initialization seeds the Hebbian fold bifurcation.}
  \label{fig:dmft}
\end{figure}

 Results are shown in Figure~\ref{fig:dmft}. In the memory-locking regime ($\lambda = 2.2$ and $\lambda = 3.5$), the fm-DMFT ($L=4$) tracks full $N=320$ trajectories accurately, converging to the same final conviction. In the subcritical regime ($\lambda = 1.0$), the fm-DMFT also predict the dynamic behavior. However, the gap between simulations and theory remains especially for a larger time due to the critical slowing-down at the transition onset.
 As shown in Fig.~\ref{fig:dmft}b, $C(t_0, t_0 + \Delta t)$ depends explicitly on the waiting time $t_0$ (breaking time-translation invariance) and plateaus closer to $1$ as $t_0$ grows, signaling complete freezing into the learned attractor. At finite $N$ and large $t$, however, $J_{ij}^{\mathrm{rand}}(t)$ decays exponentially while the Hebbian matrix approaches $J_{ij}^{\mathrm{Hebb}}(t) \approx \frac{\lambda}{N} m_i m_j$. Substituting this rank-1 coupling into $\sigma_i^2(t)$ gives a nonzero finite-size floor,
or equivalently, $\sigma_{\mathrm{Hebb}}(t) \approx \frac{\beta\lambda\,q(t)\sqrt{1 - q(t)}}{\sqrt{N}}$, which implies that $N$ sets the overall $N^{-1/2}$ scale, whereas $\lambda$ and the residual uncertainty $\sqrt{1 - q(t)}$ set the specific plateau height.
 Fig.~\ref{fig:dmft}c confirms the exponential decay $\sigma(t) = \beta g e^{-t/\tau_J}\sqrt{1 - q(t)}$ until hitting the finite-size rank-1 floor $\mathcal{O}(N^{-1/2})$. Finally, Fig.~\ref{fig:dmft}d demonstrates the joint phase boundary in $(\beta g, \beta\lambda)$: both initial glassy order ($\beta g > 0.674$) \emph{and} supercritical Hebbian gain ($\beta\lambda > 2.017$) are jointly required for the system to settle into a persistent memory state from unbiased small initial conditions.

\textit{Conclusion}---
In this paper, we study the mechanics of recently proposed AIM by incorporating variance feedback into the mean-field dynamics. Moreover, we study an adaptive communication network under Hebbian learning.
The new model reveals two types of phase transition. The first is the continuous transition to heterogeneous opinion state triggered by increasing coupling gain or lowering the temperature; the second is the discontinuous saddle-node bifurcation for the adaptive system, predicting the coexistence of rank-one memory and no-opinion states. Our model also predicts timescale separation yields aging, freezing and fluctuation collapse. In addition, with learning, the initial bulk of the interaction spectrum collapses to zero, while isolated outlier emerges, corresponding to the imprinted opinion pattern. The no-opinion state is achieved when the exponential decay of initial interaction outpaces Hebbian feedback. Whether these testable characteristics of the modified AIM exist in realistic agent collaboration remains to be explored.

%%%%%%%%%%%%%%%%%%%%%%%%%%%%%%%%%%%%%%%%%%%%%%%%%%%%%%%
\section{Acknowledgments}
This research was supported by the National Natural Science Foundation of China for
Grant number 12475045, and Guangdong Provincial Key Laboratory of Magnetoelectric Physics and Devices (No. 2026B1212170049). 
%%%%%%%%%%%%%%%%%%%%%%%%%%%%%%%%%%%%%%%%%%%%%%%%%%%%%%%%%%%%%%%
\section{AI use statement}
The results reported in this study were generated through extensive interaction with the AI models GPT-6.3 Astra and Gemini Helium. These models were used for theoretical derivations and coding, guided by the author. The author take full responsibility for the scientific content.

%\section{Appendix}

%%%%%%%%%%%%%%%%%%%%%%%%%%%%%%%%%

%\bibliography{ref}

%%%%%%%%%%%%%%%%%%%%%%%%%
\newpage
\onecolumngrid
\appendix
\section{Dynamical cavity derivation of DMFT equations}
To obtain Eq.~\eqref{eq:dmft_mu} directly without path integrals, we isolate a probe agent $i = 0$ and define the \emph{cavity system} $\{m_j^{\setminus 0}(t)\}_{j=1}^{N-1}$ obtained by removing all couplings to node~$0$~\cite{Zou-2024}. Reintroducing node~$0$ acts on each remaining agent $j \ge 1$ as a weak external field perturbation of order $\mathcal{O}(N^{-1/2})$:
\begin{equation*}
  \delta h_j(t) = \beta e^{-t/\tau_J} J_{j0}^{(0)}\, m_0(t) + \mathcal{O}(N^{-1}),
\end{equation*}
where the Hebbian coupling contribution is $\mathcal{O}(N^{-1})$ per edge. Expanding $m_j(t)$ to linear order in $\delta h_j$ via the cavity linear response function $R_j(t, s) \equiv \delta m_j^{\setminus 0}(t)/\delta h_j(s)$ gives
\begin{equation*}
  m_j(t) = m_j^{\setminus 0}(t) + \int_0^t ds\, R_j(t, s)\,\delta h_j(s) + \mathcal{O}(N^{-1}).
\end{equation*}
Substituting this expansion into Eq.~\eqref{eq:mu_expanded} for $i = 0$ separates $\mu_0(t)$ into three leading-order terms as $N \to \infty$:
\begin{enumerate}\setlength{\itemsep}{2pt}\setlength{\parskip}{0pt}
  \item \textbf{Gaussian disorder noise $\eta(t)$:} Because $J_{0j}^{(0)}$ is independent of the cavity trajectories $m_j^{\setminus 0}$, the sum $\eta(t) \equiv \beta e^{-t/\tau_J}\sum_{j=1}^{N-1} J_{0j}^{(0)} m_j^{\setminus 0}(t)$ is a zero-mean Gaussian process (by the central limit theorem) with two-time covariance
  \begin{equation*}
    \langle \eta(t)\eta(s) \rangle = \beta^2 e^{-(t+s)/\tau_J} \sum_{j=1}^{N-1} \mathbb{E}\!\bigl[(J_{0j}^{(0)})^2\bigr]\, \langle m_j^{\setminus 0}(t) m_j^{\setminus 0}(s) \rangle \xrightarrow{N\to\infty} \beta^2 g^2 e^{-(t+s)/\tau_J} C(t, s).
  \end{equation*}
  \item \textbf{Onsager reaction kernel (from symmetry):} The linear-response feedback contributes
  \begin{equation*}
    \beta^2 e^{-t/\tau_J} \sum_{j=1}^{N-1} J_{0j}^{(0)} J_{j0}^{(0)} \int_0^t ds\, e^{-s/\tau_J} R_j(t, s)\, m_0(s).
  \end{equation*}
  Because $J^{(0)}$ is symmetric ($J_{j0}^{(0)} = J_{0j}^{(0)}$), the product $(J_{0j}^{(0)})^2$ has positive mean $g^2/N$. By self-averaging (replacing $R_j$ by the population-averaged response $R$), this term converges to $\beta^2 g^2 e^{-t/\tau_J}\int_0^t ds\, e^{-s/\tau_J} R(t, s)\, m_0(s)$. (In asymmetric i.i.d.\ networks~\cite{Wen-2026}, $\mathbb{E}[J_{0j}J_{j0}] = 0$, so this Onsager term vanishes as $N \to \infty$.)
  \item \textbf{Causal Hebbian memory kernel:} Since the Hebbian sum averages over all $N - 1$ agents, self-averaging replaces the empirical overlap by the autocorrelation, $N^{-1}\sum_{j\neq 0} m_j(s)m_j(t) \to C(t, s)$, yielding the deterministic integral $(\beta\lambda/\tau_J)\int_0^t ds\, e^{-(t-s)/\tau_J} C(t, s)\, m_0(s)$.
\end{enumerate}
Similarly, the cavity variance $\sigma_0^2(t) = \beta^2 \sum_{j\neq 0} J_{0j}^2(t)(1 - m_j^2(t))$ self-averages to $\beta^2 g^2 e^{-2t/\tau_J}(1 - C(t,t))$, as the squared Hebbian contribution is $\mathcal{O}(N^{-1})$. Self-consistency closes the single-agent problem by requiring $C(t,s) = \langle m(t)m(s)\rangle_{\eta, g_0}$ and $R(t,s) = \langle \delta m(t)/\delta h_{\mathrm{ext}}(s)\rangle_{\eta, g_0}$.

 \section{Finite-window split and maximum-entropy tail}
Fix a window duration $L > 0$ and change the integration variable in the definition of $O(t)$ (post-switch Onsager reaction) to the lag $u = t - s \in [0, t]$. For $t \le L$, the entire post-switch response is retained explicitly. For $t > L$, we decompose the Onsager operator into a \emph{recent} part and an \emph{older tail}:
\begin{equation}
  O[F](t) =x(t)\int_0^L R(t, t - u)\,F(t - u)\,du + x(t)\int_L^t R(t, t - u)\,F(t - u)\,du.
  \label{eq:O_split}
\end{equation}

Define the full post-switch lag moments $\chi_j(t)$ and the residual older-tail moments $M_j(t)$ for $j \in \{0, 1\}$:
\begin{equation}
  \chi_j(t) \equiv \int_0^t u^j R(t, t - u)\,du, \qquad
  M_j(t) \equiv \chi_j(t) - \int_0^L u^j R(t, t - u)\,du = \int_L^t u^j R(t, t - u)\,du.
  \label{eq:moments}
\end{equation}
Physically, $M_0(t)$ is the total integrated susceptibility to older fields ($s < t - L$), and when $M_0(t) > 0$, the centroid $\bar{u}(t) \equiv M_1(t)/M_0(t) \in [L, t]$ measures the \emph{mean delay} of that older response.

Assume $R(t, t - u) \ge 0$ on $[L, t]$ and $M_0(t) > 0$, so that $p(u) \equiv R(t, t - u)/M_0(t)$ is a valid probability density on $[L, t]$. Among all densities $p$ sharing the same normalization and mean $\bar{u}$, the maximum-entropy (least-informative) reconstruction maximizes the differential entropy $-\int_L^t p(u)\log p(u)\,du$ via the Lagrangian:
\begin{equation}
  \mathcal{L}[p; a_0, \nu] = -\int_L^t p(u)\log p(u)\,du - a_0\!\left(\int_L^t p(u)\,du - 1\right) - \nu\!\left(\int_L^t u\,p(u)\,du - \bar{u}\right).
\end{equation}
Setting the functional derivative $\delta\mathcal{L}/\delta p(u) = 0$ yields $\log p(u) = -1 - a_0 - \nu u$. Enforcing normalization determines $a_0$ through the finite-interval partition function $Z(\nu; t)$:
\begin{equation}
  \widehat{R}(t, t - u) =
  \begin{cases}
    R_{\mathrm{recent}}(t, t - u), & 0 < u \le L, \\[3pt]
    M_0(t)\,\dfrac{e^{-\nu(t) u}}{Z(\nu(t); t)}, & L < u \le t,
  \end{cases}
  \qquad Z(\nu; t) \equiv \int_L^t e^{-\nu u}\,du.
  \label{eq:R_hat}
\end{equation}

Let $t > L$ and suppose $M_0(t) > 0$ with interior centroid $\bar{u}(t) \in (L, t)$. Then the cumulant-generating moment condition
\begin{equation}
  \mu_p(\nu) \equiv -\frac{\partial}{\partial \nu}\log Z(\nu; t) =
  \begin{cases}
    L + \dfrac{1}{\nu} - \dfrac{t - L}{e^{\nu(t - L)} - 1}, & \nu \neq 0, \\[8pt]
    \dfrac{L + t}{2}, & \nu = 0,
  \end{cases}
  \label{eq:mean_nu}
\end{equation}
admits a \textit{unique} real solution $\nu(t) \in (-\infty, +\infty)$ satisfying $\mu_p(\nu(t)) = \bar{u}(t)$.

Differentiating Eq.~\eqref{eq:mean_nu} with respect to $\nu$ gives
\begin{equation*}
  \frac{\partial \mu_p}{\partial \nu} = \frac{\partial^2}{\partial \nu^2}\log Z(\nu; t) \cdot (-1) = -\operatorname{Var}_{p_\nu}(u) < 0,
\end{equation*}
because $p_\nu$ is a nondegenerate density on the non-empty interval $[L, t]$. Thus $\mu_p(\nu)$ is strictly decreasing and continuous on $\mathbb{R}$. Moreover, as $\nu \to +\infty$ the mass concentrates at the left endpoint ($\mu_p(\nu) \to L^+$), while as $\nu \to -\infty$ the mass concentrates at the right endpoint ($\mu_p(\nu) \to t^-$). By the intermediate value theorem and strict monotonicity, every $\bar{u} \in (L, t)$ corresponds to a unique $\nu(t) \in \mathbb{R}$.

Because the domain $[L, t]$ is compact, $\nu(t) < 0$ (an increasing tail toward older lags) is completely admissible whenever $\bar{u}(t) > (L+t)/2$. Crucially, $\nu(t)$ is solved anew at each observation time $t$, so this reconstruction \textit{does not assume time-translation invariance}.

\section{Self-consistent closure via dual tangent probes}
To make the reduced theory genuinely self-contained (using \emph{zero} post-switch response data from the full reference DMFT), we must compute $\chi_0(t)$ and $\chi_1(t)$ directly inside the reduced dynamics.

Add an infinitesimal deterministic test field $\varepsilon b(s)$ inside $\mu_{\mathrm{eff}}(s)$ for $s \ge 0$ (with zero prehistory, $b(s) = 0$ for $s < 0$). Because a local perturbation of one agent leaves the macroscopic kernels $C, R, \sigma$ unchanged as $N \to \infty$, we hold the realization of $\eta(t)$ fixed and differentiate Eq.~\eqref{eq:m_dyn} with respect to $\varepsilon$ at $\varepsilon = 0$. Defining the tangent variable $Z_b(t) \equiv \partial_\varepsilon m(t)|_{\varepsilon = 0}$ and the local gain $\alpha(t) \equiv \partial_\mu f(\mu_{\mathrm{eff}}(t), \sigma(t)) = \int Dz\,\operatorname{sech}^2(\mu_{\mathrm{eff}}(t) + \sigma(t)z)$, we obtain the linear Volterra equation:
\begin{equation}
  \tau \dot{Z}_b(t) = -Z_b(t) + \alpha(t)\left[b(t) + P[Z_b](t) + \int_0^t \widehat{K}(t, s)\,Z_b(s)\,ds\right],
  \label{eq:tangent_ode}
\end{equation}
with combined post-switch kernel $\widehat{K}(t, s) \equiv x(t)x(s)\widehat{R}(t, s) + K_H(t, s)$.

By linearity and causality (with $b(s) = 0$ for $s < 0$), averaging over the path ensemble yields the exact convolution identity
\begin{equation}
  \langle Z_b(t)\rangle = \int_0^t R(t, s)\,b(s)\,ds.
\end{equation}
Choosing the two elementary monomial probes switched on at $s = 0$—the \textbf{constant probe} $b_c(s) = 1$ and the \textbf{ramp probe} $b_r(s) = s$—extracts the exact lag moments algebraically:
\begin{align}
  \langle Z_c(t)\rangle &= \int_0^t R(t, s)\,ds = \int_0^t R(t, t - u)\,du = \chi_0(t), \\
  \langle Z_r(t)\rangle &= \int_0^t s\,R(t, s)\,ds = \int_0^t (t - u)\,R(t, t - u)\,du = t\,\chi_0(t) - \chi_1(t),
\end{align}
which immediately inverts to the closed moment formulas:
\begin{equation}
  \boxed{\;\chi_0(t) = \langle Z_c(t)\rangle, \qquad \chi_1(t) = t\,\langle Z_c(t)\rangle - \langle Z_r(t)\rangle.\;}
  \label{eq:probe_moments}
\end{equation}
Subtracting the explicit recent window contributions ($0 < u \le L$) from $\chi_0$ and $\chi_1$ closes $M_0(t)$ and $M_1(t)$ entirely within the reduced system.

\section{Discrete-Time Algorithm and Memory Complexity}

Let $t_n = n\Delta$ with dimensionless step $\delta = \Delta/\tau$, preparation steps $b = t_p/\Delta$ (indices $k = -b, \dots, -1$), and explicit window width $W = L/\Delta$. For any learning step $n$, define the older-history cutoff $j = \max(0, n - W)$.

At step $n$, let $D_{nk} = \partial m_n/\partial h_k$ denote the tangent variable for a unit field held over step $k$, and let $r_{nk} = \langle D_{nk}\rangle$ (which already incorporates the quadrature weight $\Delta$).

\begin{enumerate}\setlength{\itemsep}{2pt}\setlength{\parskip}{0pt}
  \item \textbf{Empirical covariance and Cholesky noise:} Compute $C_{nk} = M^{-1}\sum_{a=1}^M m_n^a m_k^a$ for all $k \le n$ (including the frozen interval). Append row $n$ to the lower-triangular Cholesky factor $B$ of $C + 10^{-11}I$, and form the Gaussian field for each path $a$ using independent standard normal innovations $\xi_k^a$:
  \begin{equation}
    \eta_n^a = x_n \sum_{k \le n} B_{nk}\,\xi_k^a.
  \end{equation}

  \item \textbf{Discrete tail reconstruction ($0 \le k < j$):} From the two probe averages $\langle Z_{c,n}\rangle$ and $\langle Z_{r,n}\rangle$, compute the residual older mass and time-weighted sum:
  \begin{equation}
    M_{0,n} = \langle Z_{c,n}\rangle - \sum_{k=j}^{n-1} r_{nk}, \qquad
    S_n = \langle Z_{r,n}\rangle - \sum_{k=j}^{n-1} t_k r_{nk}.
  \end{equation}
  (If $j = 0$ or $M_{0,n} < 10^{-11}$, set $\widehat{r}_{nk} = 0$; if $j = 1$, assign $\widehat{r}_{n0} = M_{0,n}$.) For $j \ge 2$, define $\theta_n = \nu_n \Delta$ (since index $k$ increases toward the present) and solve the discrete maximum-entropy system via bisection on $\theta_n \in [-30, 30]$ (36 iterations suffices to machine/tolerance accuracy, subtracting $\max_a \theta_n a$ before exponentiation to prevent overflow):
  \begin{equation}
    \widehat{r}_{nk} = M_{0,n}\,\frac{\exp(\theta_n k)}{\sum_{a=0}^{j-1}\exp(\theta_n a)}, \qquad
    \sum_{k=0}^{j-1} k\,\widehat{r}_{nk} = \frac{S_n}{\Delta}.
  \end{equation}
  For recent indices $j \le k < n$, keep $\widehat{r}_{nk} = r_{nk}$ exactly.

  \item \textbf{Exact exponential Hebbian kernel and state update:} Holding past opinions piecewise constant over $[t_k, t_{k+1}]$ integrates the exponential Hebbian weight analytically, yielding the unified post-switch kernel for $0 \le k < n$:
  \begin{equation}
    K_{nk} = x_n x_k \widehat{r}_{nk} + \beta\lambda\bigl(1 - e^{-\Delta/\tau_J}\bigr) e^{-(t_n - t_{k+1})/\tau_J} C_{nk}.
    \label{eq:discrete_K}
  \end{equation}
  With preparation feedback $P_n = x_n \sum_{k < 0} x_k r_{nk} m_k$, local field $\mu_n = \eta_n + P_n + \sum_{k=0}^{n-1} K_{nk} m_k$, and $\sigma_n = x_n\sqrt{\max(1 - C_{nn}, 0)}$, advance the opinions and all active tangent probes simultaneously:
  \begin{align}
    m_{n+1} &= (1 - \delta) m_n + \delta f(\mu_n, \sigma_n), \\
    Z_{b, n+1} &= (1 - \delta) Z_{b, n} + \delta \alpha_n\!\left(b_n + P_n[Z_b] + \sum_{k=0}^{n-1} K_{nk} Z_{b, k}\right).
  \end{align}
  Inject the new impulse channel $D_{n+1, n} = (\Delta/\tau)\alpha_n$ and evict the oldest window channel once the circular buffer exceeds $W$ entries (its influence remains permanently encoded inside $Z_c$ and $Z_r$).
\end{enumerate}

With $n$ learning steps, $b$ preparation steps, and explicit window width $W = L/\Delta$, full two-time DMFT stores $\mathcal{O}\bigl((n+b)^2\bigr)$ tangent entries per sampled path. The fm-DMFT reduces per-path tangent storage to $\mathcal{O}\bigl(n(b + 2) + b^2 + W^2\bigr)$—the $b$ frozen channels plus only the $2$ probe channels $(Z_c, Z_r)$—while still requiring the dense correlation matrix $C_{nk}$, opinion histories $m_k^a$, and older-sum reconstruction.

\end{document}